\documentclass[journal]{IEEEtran}

\ifdefined\pdfminorversion
\fi

\usepackage{color}
\usepackage{amsmath,amsfonts}
\usepackage{algorithmic}
\usepackage{algorithm}
\usepackage{array}
\usepackage{stfloats}
\usepackage{url}
\usepackage{hyperref}
\usepackage{graphicx}
\usepackage{cite}
\usepackage{booktabs}
\usepackage{multirow}

\begin{document}

\title{GVC-LR: Loss-Resilient Generative Video Compression at Ultra-Low Bitrates}

\author{Tianjian~Dang,
        Sixian~Wang,~\IEEEmembership{Member,~IEEE},
        Jincheng~Dai,~\IEEEmembership{Member,~IEEE},
        Guo~Lu,~\IEEEmembership{Member,~IEEE},
        Lei~Luo,~\IEEEmembership{Member,~IEEE},
        Wenjun~Zhang,~\IEEEmembership{Fellow,~IEEE},
        and Ping~Zhang,~\IEEEmembership{Fellow,~IEEE}\par
\thanks{This work was supported in part by the National Key Research and Development Program of China under Grant 2024YFF0509700, in part by the National Natural Science Foundation of China under Grant 62601519, Grant 62371063, and Grant 62321001, in part by the Beijing Natural Science Foundation under Grant L232047, in part by Postdoctoral Fellowship Program of CPSF under Grant Number GZB20250810, in part by China Postdoctoral Science Foundation Number 2025M783515, in part by the Beijing Nova Program, and in part by the Fundamental Research Funds for the Central Universities under Grant 2026U40-6. \textit{(Tianjian Dang and Sixian Wang are co-first authors.)} \textit{(Corresponding author: Jincheng Dai.)}}
\thanks{Tianjian Dang, Jincheng Dai, and Ping Zhang are with Beijing University of Posts and Telecommunications, Beijing 100876, China (e-mail: daijincheng@bupt.edu.cn).}
\thanks{Sixian Wang, Guo Lu, and Wenjun Zhang are with Shanghai Jiao Tong University, Shanghai 200240, China.}
\thanks{Lei Luo is with Chongqing University of Posts and Telecommunications, Chongqing 400065, China.}
\vspace{-2em}
}

\markboth{IEEE Transactions on Multimedia}{T. Dang \MakeLowercase{\textit{et al.}}: GVC-LR: Loss-Resilient Generative Video Compression at Ultra-Low Bitrates}

\maketitle

\begin{abstract}
Delivering perceptually high-quality real-time video over unreliable networks remains challenging, particularly under severe bandwidth constraints. Existing loss-resilient codecs generally trade compression efficiency for robustness, limiting their effectiveness for ultra-low-bitrate transmission. Recent advances in generative video compression provide a path to preserving perceptual quality at such low bitrates. However, existing compression methods assume reliable bitstream delivery. Packet loss can invalidate entropy decoding or severely degrade both fidelity and realism. The resulting errors also propagate along the temporal prediction chain. To bridge this gap, we propose GVC-LR, a loss-resilient generative video codec for real-time transmission over severely bandwidth-constrained networks with packet loss. Unlike generative latent compression frameworks that assume complete latent delivery, GVC-LR spatially interleaves the coding latent into balanced, independently decodable descriptions. For unavailable descriptions, lightweight packet loss concealment (PLC) modules recover the missing positions from spatial context in the received descriptions and reliable temporal context from the last confirmed reference. A lookup-free quantization (LFQ) tokenizer is used only during training to supervise the predicted generative codeword. A feedback-controlled synchronization strategy keeps the entropy model, encoder, and decoder conditioned on the same confirmed reference state and excludes newly concealed P-frame features from reference updates.
Even under an extreme network condition with 78\% link-level packet loss\footnote{Throughout this paper, packet-loss rates refer to packet loss after lower-layer retransmissions and channel error correction, rather than the raw physical-channel error rate.}, GVC-LR still sustains 20 FPS without retransmission.
\end{abstract}

\begin{IEEEkeywords}
Generative video compression, real-time video communication, packet loss concealment, multiple description coding, video streaming.
\end{IEEEkeywords}

\section{Introduction}
\IEEEPARstart{R}{eal-time} video communication supports a growing range of interactive Internet services, including online conferencing, cloud gaming, teleoperation, and remote visual monitoring. However, delivering perceptually high-quality video remains difficult over unreliable networks, where severe bandwidth constraints and packet loss frequently coexist. Because retransmitted packets may miss strict playback deadlines, interactive applications cannot always rely on retransmission, while forward error correction (FEC) consumes additional bitrate and must be provisioned before the actual loss pattern is known~\cite{cheng2024grace,hu2024neuralmdc}. RTP packetization and RTCP feedback provide essential transport support~\cite{schulzrinne2003rtp,ott2006rtcpfeedback,alvestrand2021webrtc}, but they cannot reconstruct coded information that is unavailable at the playback deadline. Compression efficiency, perceptual quality, loss resilience, and end-to-end latency must therefore be considered jointly in a practical real-time codec.

Recent studies have introduced loss resilience into neural video coding. GRACE jointly optimizes a neural codec under simulated packet loss for real-time communication~\cite{cheng2024grace}, while NeuralMDC partitions latent representations into independently coded descriptions and uses a masked transformer to infer unavailable tokens~\cite{hu2024neuralmdc}. However, these methods are developed and evaluated mainly at regular bitrates, where sufficient bits allow rate-distortion-optimized codecs to retain satisfactory visual details. Unreliable networks pose greater challenges under severe bandwidth constraints, where 1080p video may need to be delivered below 800~kbps. In this regime, the available bits are insufficient to maintain pixel-level fidelity, and distortion optimization alone produces blocking artifacts and oversmoothed textures~\cite{qi2025glc}. Existing methods therefore improve robustness to packet loss, but cannot maintain perceptually acceptable reconstruction under severe bandwidth constraints and packet loss.

\begin{figure}[!t]
    \centering
    \includegraphics[width=0.98\columnwidth]{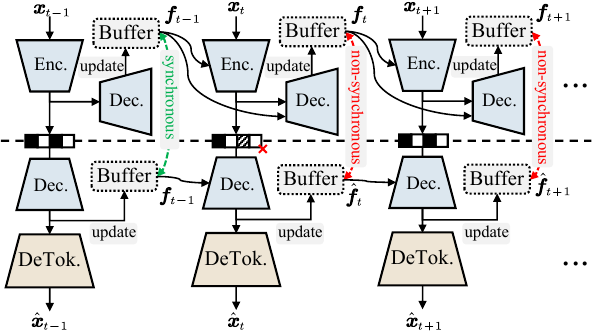}\\[0.5ex]
    \includegraphics[width=0.98\columnwidth]{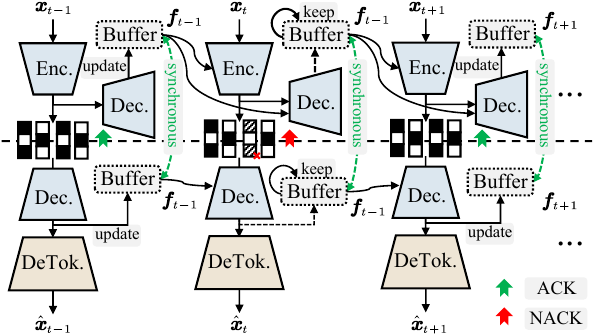}
    \caption{Codec behavior under packet loss. In the top panel, loss of a required stream in a stream-reliable GVC prevents entropy decoding of the current frame, and the resulting state mismatch can also invalidate subsequent predictive streams. In the bottom panel, guided by frame-level feedback, GVC-LR decodes available descriptions but updates its predictive reference only upon complete reception.}
    \label{fig:motivation}
\end{figure}

To preserve visual quality under severe bandwidth constraints, recent research has turned to generative video compression. By incorporating generative priors, current methods can synthesize plausible textures and retain high-fidelity details at ultra-low bitrates~\cite{yang2022plvc,qi2025glc,ma2026diffvcrt,xue2025s2vd,li2026yoda,GVC-RT}. In particular, generative latent coding compresses the latent tokens learned by a pretrained generative tokenizer, allowing compression errors to be compensated by the generative reconstruction path~\cite{qi2025glc}. However, existing works generally assume reliable delivery. Losing a required latent or side-information stream can prevent entropy decoding of the current frame. If the encoder and decoder then update their temporal references differently, the resulting state mismatch also invalidates subsequent predictive streams, as illustrated in Fig.~\ref{fig:motivation}. Morphe considers generative streaming over weak networks through low-resolution latent transmission and receiver-side super-resolution~\cite{morphe2026}. Nevertheless, its reconstruction quality is constrained by the information retained in the low-resolution representation, while chunk-based coding introduces a structural delay. Existing work therefore leaves packet-loss resilience and low-delay operation unresolved for generative coding under severe bandwidth constraints.

To bridge this gap, we propose GVC-LR, a loss-resilient generative video codec for source-resolution, low-delay real-time transmission at ultra-low bitrates. GVC-LR redesigns the generative latent coding path around three coupled requirements. The received representation must remain decodable without unavailable payloads. Missing latent positions must be recovered consistently with the generative space to preserve perceptual quality. Predictive coding must also use a synchronized reference that excludes concealed P-frame features. First, GVC-LR spatially interleaves the coding latent into balanced descriptions and independently entropy-codes each description with its associated side information, converting packet loss from an all-or-nothing decoding failure into structured latent missingness. Second, lightweight PLC combines intra-frame spatial recovery with inter-frame temporal correction. During loss-aware training, a pretrained lookup-free quantization (LFQ) tokenizer guides the recovered latent toward generative codewords. Third, a feedback-controlled synchronization strategy conditions the entropy model, encoder, and decoder on the same confirmed state, preserving entropy-decoding consistency. Concealed P-frame features are excluded from reference updates. Grouped description processing and asynchronous entropy-model scheduling further preserve low-delay real-time operation.

Benefiting from these designs, GVC-LR achieves a favorable balance among compression efficiency, perceptual quality, loss resilience, and coding latency.
At an 800-kbps target, GVC-LR reconstructs 98.1\% of frames under 40\% packet loss without retransmission, outperforming WebRTC-based baselines in both frame availability and perceptual quality. In steady-state replay on an RTX 4090 including actual codec execution and queueing, all tested P-frames are reconstructed within 100 ms at both 0\% and 20\% loss.

In summary, the main contributions are as follows:
\begin{itemize}
    \item We propose GVC-LR, a loss-resilient generative video codec for stable, low-delay real-time streaming of source-resolution video over unreliable links at ultra-low bitrates.

    \item We introduce balanced, independently entropy-decodable descriptions together with lightweight spatial and temporal PLC. Generative space supervision guides latent recovery, while feedback-controlled synchronization maintains entropy-decoding consistency and excludes concealed P-frame features from reference updates.

    \item Extensive offline and WebRTC evaluations demonstrate perceptually efficient, loss-resilient, real-time operation on unreliable low-bandwidth links.
\end{itemize}

\section{Related Work}

\subsection{Generative Video Compression}
Neural video compression (NVC) improves rate-distortion performance through learned transforms, entropy models, and temporal prediction. Early methods, represented by DVC~\cite{lu2019dvc}, followed motion-estimation and residual-coding architectures, while subsequent works exploited richer spatial-temporal contexts for conditional coding~\cite{li2021dcvc,li2023dcvcdc,li2024dcvcfm}. DCVC-RT further streamlined this pipeline for practical real-time coding~\cite{jia2025dcvcrt}. While these distortion-optimized codecs perform well at regular bitrates, they tend to produce oversmoothed textures when constrained bandwidth leaves insufficient bits to preserve pixel-level details~\cite{qi2025glc}.

Generative video compression (GVC) addresses this limitation by incorporating generative priors and perceptual objectives. PLVC introduced adversarial training for perceptual video coding~\cite{yang2022plvc}, while GLC-Video aligned coded representations with a pretrained generative tokenizer~\cite{qi2025glc}. Recent diffusion-based methods further explore accelerated generation and semantic-temporal guidance~\cite{ma2026diffvcrt,xue2025s2vd,li2026yoda}. These methods provide a perceptually oriented generative space at ultra-low bitrates, but generally assume complete delivery of the coded latent and its side information. Morphe considers weak-network streaming through low-resolution foundation-model-based transmission and receiver side super-resolution~\cite{morphe2026}. However, its reconstruction is bounded by the information retained in the low-resolution representation, while foundation-model inference and chunk-based processing increase computation and structural latency. Loss-resilient generative streaming that simultaneously supports source-resolution reconstruction, ultra-low-bitrate operation, and low-delay real-time coding therefore remains insufficiently explored.

\begin{figure*}[!t]
    \centering
    \includegraphics[width=0.98\textwidth]{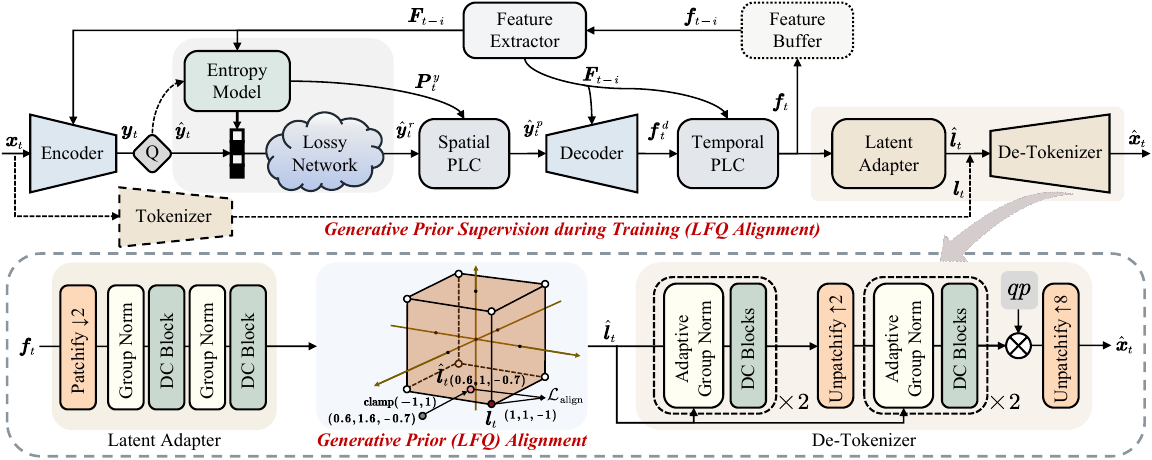}
    \caption{Overview of GVC-LR. The quantized coding latent is partitioned into independently entropy-coded descriptions before transmission. At the receiver, spatial PLC produces the completed latent $\hat{\boldsymbol{y}}_t^p$, and temporal PLC refines the decoded feature $\boldsymbol{f}_t^d$ into $\boldsymbol{f}_t$ using the last confirmed temporal feature $\boldsymbol{F}_{t-i}$. The dashed tokenizer path provides LFQ supervision during training and is removed at inference. Detailed module designs are shown in Fig.~\ref{fig:key_modules}.}
    \label{fig:system_overview}
\end{figure*}

\subsection{Multiple Description Coding}
Multiple description coding (MDC) represents a source with several independently decodable descriptions, allowing reconstruction from any received subset~\cite{wang2001mdc,kazemi2014mdc}. Classical MDC distributes correlated information through spatial, temporal, or transform-domain partitioning~\cite{shirani2006contentmdc}, while learned MDC jointly optimizes description generation and reconstruction~\cite{zhao2022lmdc}. NeuralMDC extends this idea to video by splitting latent tokens into descriptions and using a masked Transformer for entropy modeling and missing-token prediction~\cite{hu2024neuralmdc}. Independently coding these descriptions introduces an inherent trade-off between loss resilience and coding efficiency because entropy dependencies cannot be fully exploited. More importantly, existing neural MDC methods are primarily developed at conventional bitrates and optimized for pixel-fidelity objectives. How to combine MDC-based partial decodability with the perceptual advantages of generative video coding at ultra-low bitrates remains an open problem.

\subsection{Loss-Resilient Neural Visual Coding}
Feedback-based error control has long been studied for predictive video coding. Reference picture selection (RPS), standardized in H.263 Annex~N and reviewed by Girod and F{\"a}rber, uses receiver feedback to select a previously confirmed picture and thereby limit temporal error propagation~\cite{itu2005h263,girod1999feedback}. In conventional hybrid codecs, a reference mismatch primarily causes reconstruction drift because entropy decoding is not conditioned on reconstructed reference features. In learned predictive codecs, however, the reference also determines the conditional probability model; inconsistent states can therefore invalidate arithmetic decoding in addition to degrading reconstruction quality.

Recent loss-resilient neural coding methods further recover visual information unavailable at the playback deadline~\cite{cheng2024grace,wang2025resicomp,11397223,li2026reparo,morphe2026}. GRACE jointly optimizes a predictive neural video codec under simulated packet loss and controls temporal error propagation through state resynchronization~\cite{cheng2024grace}. ResiComp develops a masked latent model that performs both entropy modeling and packet loss concealment for neural image compression~\cite{wang2025resicomp}, while Reparo uses generative priors to recover missing visual information in a frame-independent video-conferencing codec~\cite{li2026reparo}. These methods primarily investigate loss-resilient visual coding at regular bitrates. However, existing loss-resilience mechanisms have not been established for source-resolution, low-delay generative video coding under severe bandwidth constraints and packet loss.

\section{Methodology}
\label{sec:methodology}

\subsection{Framework Overview}
\label{sec:problem_overview}

\begin{figure*}[!t]
    \centering
    \includegraphics[width=0.98\textwidth]{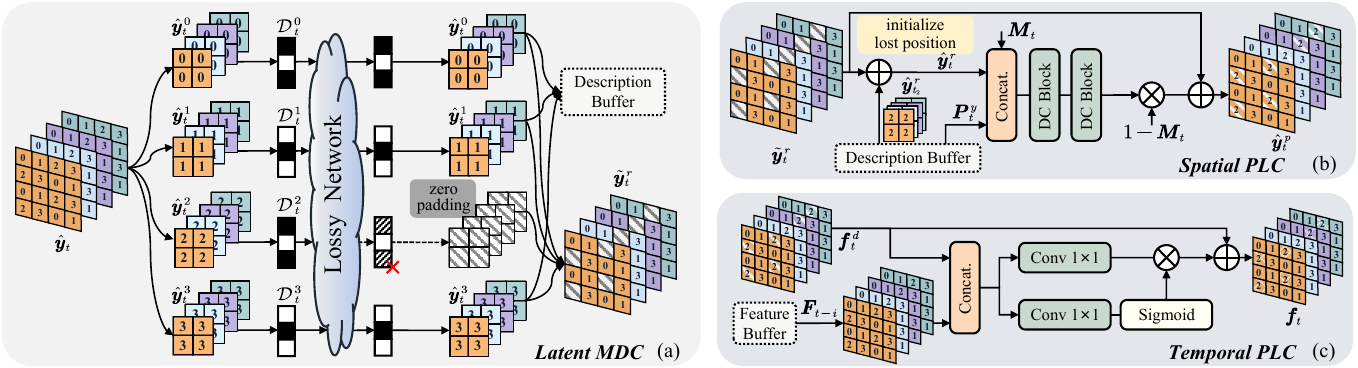}
    \caption{Key components of GVC-LR. (a) Spatial interleaving forms balanced descriptions and inverse-interleaves received groups into zero-padded $\tilde{\boldsymbol{y}}_t^r$. (b) Spatial PLC initializes lost positions from the description buffer to form $\hat{\boldsymbol{y}}_t^r$, predicts unavailable positions, and merges them with $\tilde{\boldsymbol{y}}_t^r$. (c) Temporal PLC reuses the backbone feature extractor and applies a residual correction before reconstruction.}
    \label{fig:key_modules}
\end{figure*}

The end-to-end causal coding and recovery path of GVC-LR is illustrated in Fig.~\ref{fig:system_overview}, with its key components detailed in Fig.~\ref{fig:key_modules}. Let $\boldsymbol{x}_t$ denote the source frame at time $t$, and let $\tau<t$ denote the index of the latest reference frame jointly confirmed by the encoder and decoder. Its buffered feature $\boldsymbol{f}_\tau$ constitutes the shared predictive state $\mathcal{S}_\tau$. Before coding $\boldsymbol{x}_t$, both endpoints keep $\mathcal{S}_{\tau}$, from which the feature extractor $F_e(\cdot)$ derives the temporal feature $\boldsymbol{F}_{t-i}$, where $i=t-\tau$. The generative coding backbone, LFQ alignment, and lightweight de-tokenizer follow DCVC-RT and GVC-RT~\cite{jia2025dcvcrt,GVC-RT}. Following the efficient conditional coding design of DCVC-RT~\cite{jia2025dcvcrt}, the encoder maps $\boldsymbol{x}_t$ and $\boldsymbol{F}_{t-i}$ to the continuous coding latent $\boldsymbol{y}_t$, which is quantized as $\hat{\boldsymbol{y}}_t$. GVC-LR then spatially interleaves $\hat{\boldsymbol{y}}_t$ into $K=2n$ descriptions before independent hyperprior and entropy coding. Each description $\mathcal{D}_t^k$ carries its own primary-latent and side-information streams. Given the shared predictive state and required frame header, it can be entropy-decoded without other current-frame payloads.

At the receiver, let $a_t^k=1$ if all packets of $\mathcal{D}_t^k$ arrive before the playback deadline, and $a_t^k=0$ otherwise. The received descriptions are independently entropy-decoded and returned to their original spatial positions, whereas an unavailable description is not passed to the entropy decoder. Its latent and conditioning values are instead initialized from the most recently received values of the same description. Guided by the resulting reception mask, spatial PLC predicts only the unavailable latent positions while preserving all received values. The feature decoder then maps the completed latent to $\boldsymbol{f}_t^d$ using the temporal feature $\boldsymbol{F}_{t-i}$, and temporal PLC provides an additional inter-frame correction for loss-affected P-frames. The corrected feature is finally mapped to the generative codeword and reconstructed frame through the lightweight generative reconstruction path. During loss-aware training, the recovered generative codeword is aligned with the signed codeword of a pretrained LFQ tokenizer, which is absent from inference.

GVC-LR further separates current-frame reconstruction from predictive-state evolution. A partially received P-frame can be concealed and displayed, but its loss-concealed feature is not admitted into the predictive buffer. Only fully received P-frames are eligible for reference confirmation through frame-level feedback; subsequent P-frames use the latest jointly confirmed state $\mathcal{S}_{\tau}$. The transmitted representation, recovery path, and state-control mechanism thereby provide partial decodability, generative latent recovery, and stable predictive coding under packet loss, respectively. Their detailed designs are presented in the following subsections.

\subsection{Balanced Multi-Description Latent Coding}
\label{sec:md_coding}
The purpose of multi-description coding in GVC-LR is to establish partial decodability. Simply packetizing a stream-reliable latent into multiple payloads is insufficient because the partitions still share entropy context; losing one payload can therefore invalidate the remaining streams. GVC-LR therefore performs description separation before hyperprior and entropy coding. This converts an all-or-nothing entropy-decoding failure into structured missingness in the coding latent.

To achieve this, each description must own all transmitted information required for its entropy decoding without depending on other descriptions, while its assigned latent samples should remain spatially distributed and balanced. This stage trades a small, controllable coding overhead (quantified in Sec.~\ref{sec:experiments}) for partial decodability, while preserving the perceptual coding efficiency of the generative backbone.

Let $\boldsymbol{y}_t\in\mathbb{R}^{h\times w\times C}$ denote the continuous coding latent before quantization, and let $\hat{\boldsymbol{y}}_t$ denote its quantized counterpart. For spatial indices $i\in\{0,\ldots,h-1\}$ and $j\in\{0,\ldots,w-1\}$, we define the description map $g\in\{0,\ldots,K-1\}$ as:
\begin{equation}
    g(i,j)=\big(j+n(i\bmod 2)\big)\bmod 2n.
    \label{eq:split_mapping}
\end{equation}
As illustrated in Fig.~\ref{fig:key_modules}(a), adjacent rows shift their assignments by $n$. Each description consequently samples both row parities and remains dispersed across the latent plane, while all descriptions contain nearly the same number of positions. If $w$ is not divisible by $K$, the shorter group rows are padded only for convolution and cropped during inverse interleaving. Consequently, losing a description produces spatially dispersed holes across the latent plane rather than a contiguous erasure, providing rich local context for subsequent concealment.

The positions assigned by $g(i,j)$ form the quantized latent group $\hat{\boldsymbol{y}}_t^k$ of description $\mathcal{D}_t^k$. Partitioning the primary latent alone does not guarantee independent decoding because its probability model may still depend on shared side information.

We therefore perform hyperprior analysis, temporal-prior partitioning, and spatial entropy modeling separately for each group. Each description contains an entropy-coded primary-latent stream and its corresponding side-information stream, and the probability parameters are derived from information within that description and the synchronized temporal context. Losing $\mathcal{D}_t^k$ therefore removes only its assigned samples and does not prevent any $\mathcal{D}_t^{k'}$ $(k'\neq k)$ from being decodable.

After entropy decoding, inverse interleaving returns every available group to its original positions. The binary spatial mask $\boldsymbol{M}_t$ marks these received positions. An unavailable description is never passed to the entropy decoder. Its positions remain explicit structured holes, which are initialized and recovered as described next.

\subsection{Generative-Space-Aligned PLC}
\label{sec:generative_plc}
\label{sec:latent_recovery}

Independent descriptions convert packet loss into structured holes in the coding latent, but they do not determine how these holes should be recovered. In a generative codec, recovery should not be defined only by pixel-space error; the recovered representation must remain compatible with the generative space used by the reconstruction path. We therefore formulate PLC as generative-space-aligned latent recovery.

The most recently received description provides only an initialization. A lightweight mask-conditioned spatial PLC performs the primary recovery, while a pretrained lookup-free quantization (LFQ) tokenizer constrains the recovered generative codeword during training. Temporal PLC is applied afterward as an inter-frame correction for loss-affected frames.

GVC-LR caches the most recently received primary latent group together with its fused conditioning tensor for each description. A received description refreshes both entries, whereas an unavailable description leaves them unchanged.
Let $t_k$ denote the cached frame index for description $k$ before decoding frame $t$; these indices need not coincide with each other or with $\tau$.

After inverse interleaving, received values (marked by $M_t$) are placed at their original positions, and missing positions are initialized from the corresponding cached group. When no valid or shape-compatible cache is available (e.g., for I-frames or uninitialized descriptions), missing positions use zero initialization. Figure~\ref{fig:key_modules}(b) illustrates the resulting $\hat{\boldsymbol{y}}_t^r$, $\hat{\boldsymbol{y}}_{t_2}^2$, and $\boldsymbol{P}_t^y$ when description 2 is lost. These histories are reset at the end of each GOP.

As shown in Fig.~\ref{fig:key_modules}(b), the intra-frame-conditioned spatial PLC performs the main recovery in one pass:
{
\begin{equation}
    \hat{\boldsymbol{y}}_t^p=
    \boldsymbol{M}_t\odot\hat{\boldsymbol{y}}_t^r+
    (1-\boldsymbol{M}_t)\odot
    F_{\mathrm{lat}}\big([\hat{\boldsymbol{y}}_t^r,
    \boldsymbol{P}_t^y,\boldsymbol{M}_t]\big).
    \label{eq:latent_recovery}
\end{equation}
}
Here, $[\cdot]$ denotes channel-wise concatenation. $F_{\mathrm{lat}}$ contains two depthwise convolution blocks followed by a $1\times1$ projection. The hard mask preserves every received value and applies the prediction only to unavailable positions.

The completed latent is mapped by the backbone feature decoder to $\boldsymbol{f}_t^d$. After the inter-frame correction described below, the final feature $\boldsymbol{f}_t$ is supplied to the generative reconstruction path. Let $\hat{\boldsymbol{l}}_t$ denote the corresponding generative codeword. Following the bounded signed geometry of LFQ, the latent adapter output is clamped to $[-1, 1]$ to obtain $\hat{l}_t$. Optimizing this recovery path only in pixel space does not explicitly constrain $\hat{\boldsymbol{l}}_t$ to remain in the latent space expected by the generative decoder. We therefore use a pretrained LFQ tokenizer as a training-time teacher, and let $\boldsymbol{l}_t$ denote the signed LFQ codeword produced from $\boldsymbol{x}_t$~\cite{luo2024open}.

Generative space supervision is particularly suitable for the recovery path because LFQ assigns a continuous tokenizer latent to a signed codeword according to its component-wise sign pattern. The lightweight de-tokenizer is adapted to this signed latent geometry.

In particular, crossing zero changes the corresponding codeword sign even when the resulting image-domain error is small. We therefore use directional alignment together with a margin loss: the former preserves the overall codeword orientation, while the latter keeps each recovered component on the target side of the LFQ decision boundary with sufficient magnitude. The alignment objective is
\begin{equation}
\begin{aligned}
    \mathcal{L}_{\mathrm{cos}}={}&1-
    \operatorname{cos}(\hat{\boldsymbol{l}}_t,\boldsymbol{l}_t),\\
    \mathcal{L}_{\mathrm{margin}}={}&
    \left\langle\left[m-\hat{\boldsymbol{l}}_t\odot
    \boldsymbol{l}_t\right]_+\right\rangle,\\
    \mathcal{L}_{\mathrm{align}}={}&w_{\mathrm{cos}}\mathcal{L}_{\mathrm{cos}}+
    w_{\mathrm{margin}}\mathcal{L}_{\mathrm{margin}}.
\end{aligned}
\label{eq:generative_alignment}
\end{equation}
Here, the cosine is averaged over the codeword lattice, $\langle\cdot\rangle$ denotes element-wise averaging, $[\cdot]_+$ is the positive-part operator, and $m$ is the sign-consistency margin. Together, the two terms provide direct supervision in the representation expected by the generative decoder rather than relying only on errors measured after image reconstruction. The tokenizer is frozen during loss-aware training and removed at inference.

Generative-space-aligned latent recovery provides the primary missing-content estimate. For a loss-affected P-frame, however, residual inconsistency may remain after the feature decoder because spatial PLC mainly exploits intra-frame latent and entropy context. The temporal PLC supplies a complementary inter-frame correction by reusing $\boldsymbol{F}_{t-i}$, which the backbone has already extracted from the confirmed reference. As shown in Fig.~\ref{fig:key_modules}(c), it concatenates $\boldsymbol{f}_t^d$ with this temporal feature. Two $1\times1$ heads then predict a gated residual, which is added to $\boldsymbol{f}_t^d$ to obtain $\boldsymbol{f}_t$. Reusing the backbone context avoids a separate feature-extraction branch.

\subsection{Reference Synchronization and Real-Time Operation}
\label{sec:reference_management}

\subsubsection{ACK/NACK-Controlled Reference Synchronization}
GVC-LR follows the feedback-controlled reference-selection principle of classical RPS~\cite{itu2005h263,girod1999feedback}, but applies it to the shared learned coding state rather than only to a decoded reference picture. The predictive buffer in GVC-LR has two distinct roles. First, its buffered feature is used to derive the temporal prior and entropy parameters for arithmetic coding. Second, the same state conditions the predictive encoder and feature decoder of subsequent frames. Packet loss therefore imposes both a coding-correctness constraint and a reconstruction-quality constraint on reference-state evolution.

For coding correctness, the encoder and decoder must derive identical entropy parameters. The encoder has access to the complete reconstruction of frame $t$, whereas the decoder may obtain a concealed reconstruction after description loss. If these two features are admitted into their buffers independently, the resulting states diverge. Subsequent temporal priors and probability models then differ across the two endpoints, causing the arithmetic decoder to use a distribution inconsistent with that used by the encoder. Such a mismatch can invalidate arithmetic decoding, rather than merely introduce reconstruction drift.

Merely synchronizing concealed states across the two endpoints is not a satisfactory solution. To reproduce the receiver-side concealed feature, the sender would need to synchronize the complete per-description reception pattern and maintain identical concealment histories for every frame. This fine-grained coordination introduces additional feedback latency. Even if exact synchronization were achieved, admitting the concealed feature into the predictive buffer would introduce PLC error into the conditional encoder and decoder. This error would affect the coding latent and reconstructed feature of subsequent frames, allowing a single loss event to propagate along the prediction chain. The reference strategy must therefore maintain a synchronized predictive state without admitting newly concealed P-frame features.

GVC-LR separates current-frame display from predictive-state evolution through frame-level acknowledgment (ACK) and negative acknowledgment (NACK) feedback. Before coding frame $t$, the sender processes the feedback already received and selects the latest confirmed reference index $\tau<t$. It conditions $\boldsymbol{x}_t$ on its locally reconstructed $\mathcal{S}_{\tau}$ and writes $\tau$ into the non-entropy-coded frame header. The locally reconstructed $\mathcal{S}_t$ remains a pending candidate: $\operatorname{ACK}(t)$ makes it eligible for future reference, whereas $\operatorname{NACK}(t)$ discards it as a reference candidate. The feedback controls reference selection rather than retransmission.

The receiver reads $\tau$ before entropy decoding and selects the same stored state $\mathcal{S}_{\tau}$. It maintains two state stores with different update criteria. Each successfully decoded description refreshes only its concealment history. For P-frames, $\mathcal{S}_t$ becomes eligible as a predictive reference only after all $K$ descriptions are received. A partially received P-frame can therefore be recovered for display without conditioning future coding. If any P-frame description is lost, the receiver returns a NACK and leaves the predictive state unchanged. If an ACK is delayed beyond the next coding instant, the sender continues from the earlier confirmed state. The reference identifier in the header tells the receiver when to switch states.
At startup, the receiver reports the I-frame reception bitmap so that both endpoints reconstruct an identical complete or concealed initial state before encoding the first P-frame; if no description is usable, the next available source frame is encoded as a new I-frame.
Algorithm~\ref{alg:gvc_lr_receiver} gives the resulting causal receiver procedure.

\begin{algorithm}[t]
\caption{Receiver-side recovery and state control.}
\label{alg:gvc_lr_receiver}
\footnotesize
\begin{algorithmic}[1]
\REQUIRE Frame-$t$ header and packets; predictive-state store and per-description histories, initially empty
\ENSURE Display frame; I-frame reception bitmap or P-frame ACK/NACK

{
\IF{frame $t$ is an I-frame}
    \STATE Determine its description-reception bitmap $\{a_t^k\}_{k=0}^{K-1}$
    \IF{$\sum_k a_t^k=0$}
        \STATE Send the bitmap; request a new I-frame from the next available source frame
        \STATE \textbf{return}
    \ENDIF
    \STATE Decode available descriptions and conceal missing I-frame positions to obtain $(\hat{\boldsymbol{x}}_t,\boldsymbol{f}_t)$
    \STATE Store $\mathcal{S}_t=(\boldsymbol{f}_t)$; display $\hat{\boldsymbol{x}}_t$
    \STATE Send frame index $t$ and the reception bitmap
    \STATE \textbf{return}
\ENDIF
}

\STATE Read $\tau$ and select the confirmed state $\mathcal{S}_{\tau}$
\STATE $i\leftarrow t-\tau$; $\boldsymbol{F}_{t-i}\leftarrow F_e(\mathcal{S}_{\tau})$
\FOR{$k=0$ to $K-1$}
    \IF{all packets of $\mathcal{D}_t^k$ arrive before the deadline}
        \STATE $\textsc{DecodeDescription}(\mathcal{D}_t^k,\boldsymbol{F}_{t-i})$; refresh history $k$; $a_t^k\leftarrow1$
    \ELSE
        \STATE Load its latent group and conditioning tensor from valid history $k$, or use zero initialization; $a_t^k\leftarrow0$
    \ENDIF
\ENDFOR
\IF{$\sum_k a_t^k=0$}
    \STATE Retain the previous display, send $\operatorname{NACK}(t)$, and leave the predictive state unchanged
    \STATE \textbf{return}
\ENDIF
\STATE Inverse-interleave the groups to obtain $\hat{\boldsymbol{y}}_t^r$, $\boldsymbol{P}_t^y$, and $\boldsymbol{M}_t$
\STATE $\hat{\boldsymbol{y}}_t^p\leftarrow\hat{\boldsymbol{y}}_t^r$
\IF{$\sum_k a_t^k<K$}
    \STATE $\hat{\boldsymbol{y}}_t^p\leftarrow\textsc{SpatialPLC}(\hat{\boldsymbol{y}}_t^r,\boldsymbol{P}_t^y,\boldsymbol{M}_t)$
\ENDIF
\STATE $\boldsymbol{f}_t^d\leftarrow\textsc{FeatureDecode}(\hat{\boldsymbol{y}}_t^p,\boldsymbol{F}_{t-i})$
\STATE $\boldsymbol{f}_t\leftarrow\boldsymbol{f}_t^d$
\IF{$\sum_k a_t^k<K$}
    \STATE $\boldsymbol{f}_t\leftarrow\textsc{TemporalPLC}(\boldsymbol{f}_t^d,\boldsymbol{F}_{t-i})$
\ENDIF
\STATE $\hat{\boldsymbol{x}}_t\leftarrow\textsc{GenerativeReconstruct}(\boldsymbol{f}_t)$
\IF{$\sum_k a_t^k=K$}
    \STATE Store $\mathcal{S}_t=(\boldsymbol{f}_t)$; send $\operatorname{ACK}(t)$
\ELSE
    \STATE Send $\operatorname{NACK}(t)$ and leave the predictive state unchanged
\ENDIF
\end{algorithmic}
\end{algorithm}

\subsubsection{Implementation for Real-Time Operation}
The synchronization rule above controls temporal correctness but does not remove the processing overhead introduced by independent descriptions. If every entropy path were executed sequentially, coding latency would increase with the number of descriptions. GVC-LR therefore combines grouped description processing with asynchronous entropy-model scheduling. Description groups with the same shape are concatenated along the batch dimension for hyperprior analysis, entropy-parameter generation, and symbol-index construction. Each description retains its own arithmetic-coder state to preserve independent decodability. The current CPU arithmetic-coding calls remain sequential, while the more expensive tensor preparation is grouped on the GPU.

Once the quantized latent becomes available, entropy-model operations on the GPU are issued on an auxiliary CUDA stream and overlapped with feature reconstruction on the default stream. CUDA events are inserted only where required for stream packing and reference-state updates. At the decoder, unavailable descriptions are skipped. The received descriptions are decoded with their own coder states, restored by inverse interleaving, and completed in PLC modules. The resulting implementation remains causal and processes one source frame at a time without retransmission or multi-frame parallel decoding, thereby retaining low-delay operation.

\subsection{Training Strategy}
\label{sec:training}

Training all components jointly from scratch entangles de-tokenizer adaptation, description-specific entropy modeling, and loss recovery, making the latent distribution difficult to stabilize. We therefore optimize GVC-LR in three stages: first establishing the generative reconstruction path, then training the variable-description coding backbone, and finally adapting the decoder-side recovery path under description loss.

\noindent\textbf{Stage I: LFQ-AE adaptation.}
We freeze the encoder of a pretrained LFQ tokenizer~\cite{luo2024open} and adapt the lightweight de-tokenizer to its signed latent space. The de-tokenizer is optimized using an $\ell_1$ reconstruction term, LPIPS, and a PatchGAN adversarial loss~\cite{esser2021taming}. This stage establishes the latent-to-image mapping used by the subsequent coding stages without modifying the LFQ teacher.

\noindent\textbf{Stage II: Multi-description backbone training.}
We retain the frozen tokenizer to provide the signed LFQ target $\boldsymbol{l}_t$ and keep the adapted de-tokenizer fixed. The conditional encoder, entropy model, and feature decoder are optimized to produce $\hat{\boldsymbol{l}}_t$ from the coded representation using
\begin{equation}
    \mathcal{L}_{\mathrm{code}}=
    \mathcal{R}+\lambda
    \left(\mathcal{L}_{\mathrm{rec}}+
    \mathcal{L}_{\mathrm{align}}\right),
    \label{eq:stage2_training}
\end{equation}
where $\mathcal{R}$ is the estimated rate of the descriptions, $\mathcal{L}_{\mathrm{rec}}$ combines the $\ell_1$ and LPIPS reconstruction terms, and $\mathcal{L}_{\mathrm{align}}$ is defined in Eq.~\eqref{eq:generative_alignment}. We first train with $n=2$ until convergence and then randomly sample $n\in\{2,3,4\}$ for each training GOP until the variable-description backbone converges.
Training across $n \in \{2,3,4\}$ enables the backbone to support different description granularities without retraining; we adopt $n=2$ ($K=4$) as the default operating point in Stage III and our evaluations to balance packet-loss granularity against per-description entropy overhead.

\noindent\textbf{Stage III: Loss-aware decoder adaptation.}
Starting from the converged backbone, we fix $n=2$ and remove complete descriptions independently with a probability of 5\%. The recovery and reference-selection processes in Secs.~\ref{sec:generative_plc} and~\ref{sec:reference_management} are unrolled during training. The spatial and temporal PLC modules, decoder, and de-tokenizer are jointly fine-tuned, while the encoder and entropy-coding path remain frozen. We reuse Eq.~\eqref{eq:stage2_training} without an additional recovery-specific loss; because the coding path is fixed, its reconstruction and alignment terms adapt the decoder to loss-concealed latents without changing the learned bitstream. The LFQ teacher remains frozen during training and is absent from inference.

\section{Experiments}
\label{sec:experiments}

\subsection{Training Setup}

\noindent\textbf{Datasets.} We train the generative coding backbone on Vimeo-90K~\cite{vimeo90k} and further fine-tune the predictive path using extended 29-frame sequences extracted from the original Vimeo videos~\cite{ori_vimeo}. Evaluation is conducted on UVG~\cite{UVG}, HEVC Class B~\cite{bossen2013common}, and MCL-JCV~\cite{MCLJCV}. The packet-loss experiments use the seven 1080p sequences in UVG, which are evaluated at 30~fps.

\noindent\textbf{Training Details.} The model is trained and evaluated on RGB frames. Stage I trains the asymmetric LFQ-AE using randomly cropped $256\times256$ image patches from Vimeo-90K. The LFQ latent dimension $C_l$ is set to 18, corresponding to $2^{18}=262{,}144$ signed codewords. Stages II and III use video sequences with the same crop size to learn temporal coding and loss recovery. To support variable rates within one model, each iteration samples a quantization-parameter index from 0 to 9. Following~\cite{li2023dcvcdc}, the corresponding $\lambda$ values are interpolated between 0.08 and 0.9. We use the periodic QP-offset pattern $[0,2,0,1]$ and the hierarchical distortion weights in~\cite{li2024dcvcfm}. The weights $w_{\mathrm{cos}}$ and $w_{\mathrm{margin}}$ are set to 0.2 and 0.02, respectively. The adversarial weight is fixed to $w_{\mathrm{adv}}=0.1$.

\subsection{Evaluation Setup}

\noindent\textbf{Evaluation Protocol and Baselines.}
We evaluate source-coding efficiency and end-to-end loss resilience separately. For source-coding efficiency under reliable delivery, we use the results reported under the GLC-Video~\cite{qi2025glc} evaluation protocol as the H.265/HEVC and H.266/VVC anchors, respectively. GVC-RT~\cite{GVC-RT} is included as the reliable-delivery backbone baseline. For packet-loss evaluation, the H.264 (FFmpeg/libx264), H.265 (FFmpeg/libx265), and H.266 (VVenC) implementations all use the \texttt{faster} preset. These codecs, together with DCVC-RT, GLC-Video, and GVC-RT, are evaluated over the WebRTC transport and recovery pipeline described below. GVC-LR and GRACE are evaluated using their native loss-resilience mechanisms, with GRACE using its released model with the lowest bitrate.

\noindent\textbf{WebRTC Recovery.}
For a fair and practical comparison under packet loss, baseline codecs without inherent packet-loss resilience, including both conventional and neural codecs, are integrated with WebRTC, enabling NACK-based retransmission and adaptive forward error correction (FEC) with network-aware redundancy adjustment. In contrast, our proposed method achieves intrinsic robustness to packet loss without relying on retransmission or FEC. For all methods, the reported bitrate accounts for the total transmitted data, including retransmission and FEC overhead, ensuring a consistent rate budget across different schemes.

For the main comparison, H.264, H.265, H.266, DCVC-RT, GLC-Video, and GVC-RT use a receiver deadline of 200~ms and a GOP length of 150. Their transmission priority is
\[
\text{base stream} > \text{FEC} > \text{control} > \text{budgeted RTX}.
\]
Cross-frame FEC operates on three data packets per window. For loss rates of 0\%, 5\%, 10\%, 15\%, 20\%, 25\%, 30\%, 35\%, and 40\%, the requested parity-packet cycles are $[0]$, $[1,1,0]$, $[1]$, $[1,1,2]$, $[2,2,1]$, $[2]$, $[2,2,3]$, $[3,3,2]$, and $[3]$, respectively. Effective FEC protection is reduced when required by the bitrate budget. Picture loss indication (PLI) recovery is enabled, whereas each original RTP packet can be retransmitted at most once and only when it can arrive within the deadline without exceeding the target bitrate.

\noindent\textbf{Network and Bitrate Settings.}
The main packet-loss experiments use seven 1080p UVG sequences at 30~fps, with 150 frames per sequence. We apply IID loss to RTP packets at nominal rates from 0\% to 40\% in 5-percentage-point increments. Each lossy condition in this main comparison uses four seeds. All methods use the same packet-fate process and seeds, with a one-way delay of 20~ms and a maximum RTP payload of 1200~bytes. I-frame packets are not artificially protected.

For the 500~kbps and 800~kbps settings, transport bitrate is averaged over each complete 5-s sequence and includes initial data, FEC, control, and RTP retransmission (RTX) traffic based on packet payload lengths. Base-stream packets are never dropped to meet a target. Protection is reduced to meet the target where possible. Configurations that still exceed it at the lowest usable rate are retained with their actual transport bitrate reported. GRACE is evaluated only at its native bitrate.

Additional evaluations use a measured trace from Ellis Dataset~B~\cite{ellis2011traces} and continuous 120-s sessions consisting of six 600-frame UVG segments with GOP 150. Predictive states and network queues continue across content boundaries. The long-session IID tests use 20\% loss and four seeds; trace-specific replay settings and receiver deadlines are specified with the corresponding results.

\begin{figure*}[!t]
    \centering
    \includegraphics[width=0.75\textwidth]{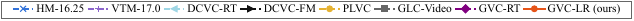}
    \includegraphics[width=0.25\textwidth]{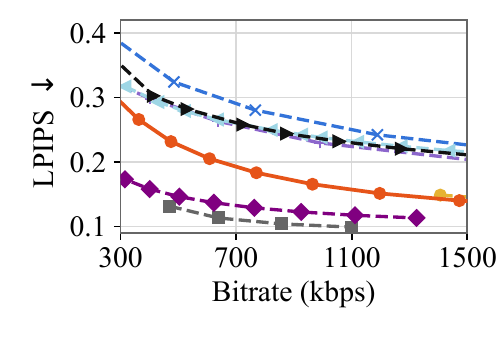}\hfill
    \includegraphics[width=0.25\textwidth]{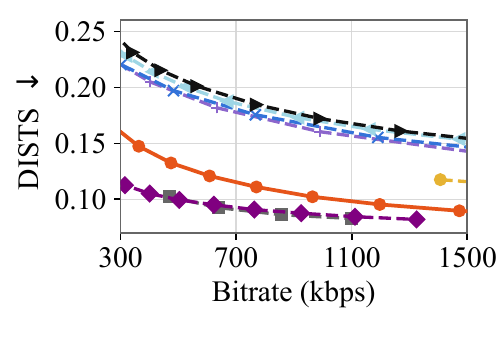}\hfill
    \includegraphics[width=0.25\textwidth]{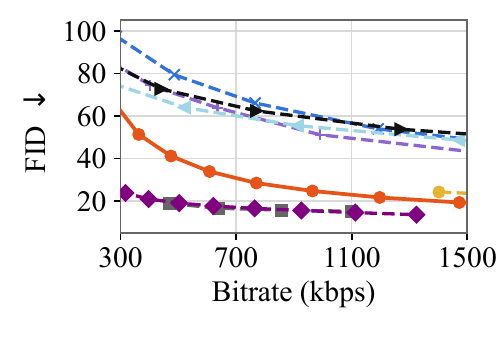}\hfill
    \includegraphics[width=0.25\textwidth]{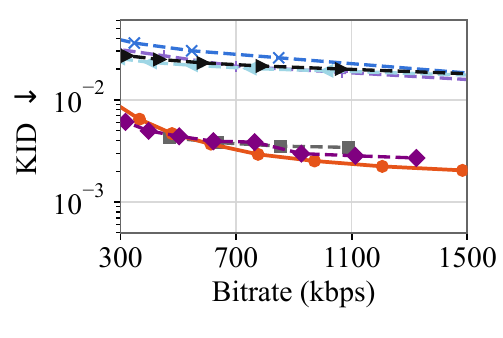}\\[-4.7mm]
    \caption{Rate-perception comparison on MCL-JCV under reliable delivery. The panels report LPIPS, DISTS, FID, and KID from left to right. Bitrate excludes transport overhead.}
    \label{fig:perceptual_compression}
\end{figure*}

\begin{figure*}[!t]
    \centering
    \includegraphics[width=\textwidth]{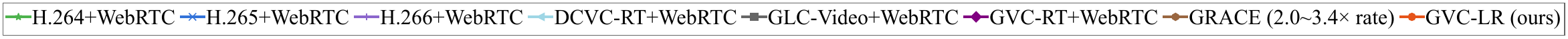}

    \begingroup
    \setlength{\tabcolsep}{0pt}
    \begin{tabular*}{\textwidth}{@{\extracolsep{\fill}}*{4}{>{\centering\arraybackslash}p{0.2425\textwidth}}}
        \includegraphics[width=\linewidth]{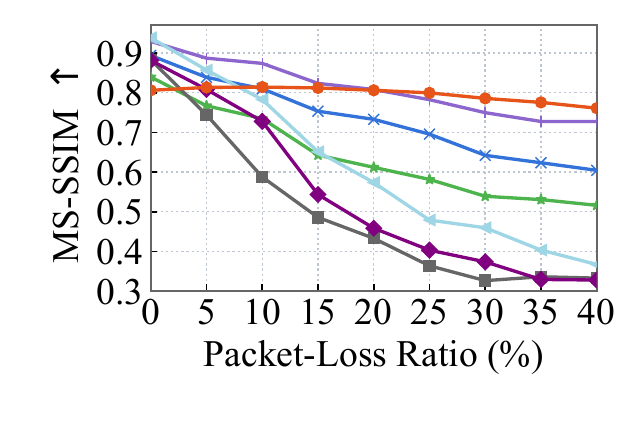} &
        \includegraphics[width=\linewidth]{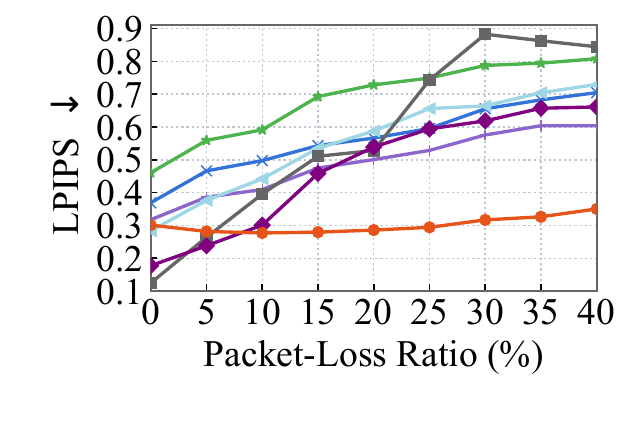} &
        \includegraphics[width=\linewidth]{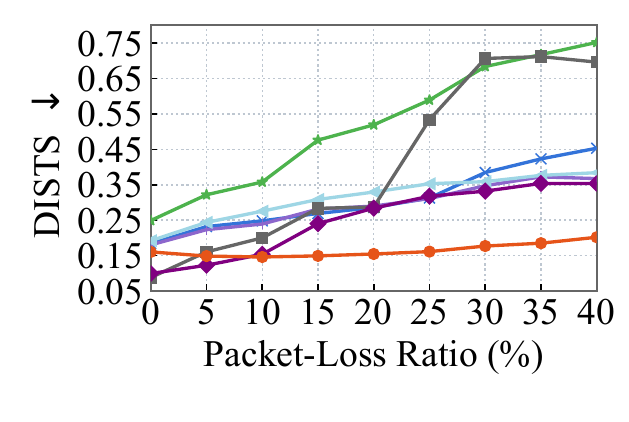} &
        \includegraphics[width=\linewidth]{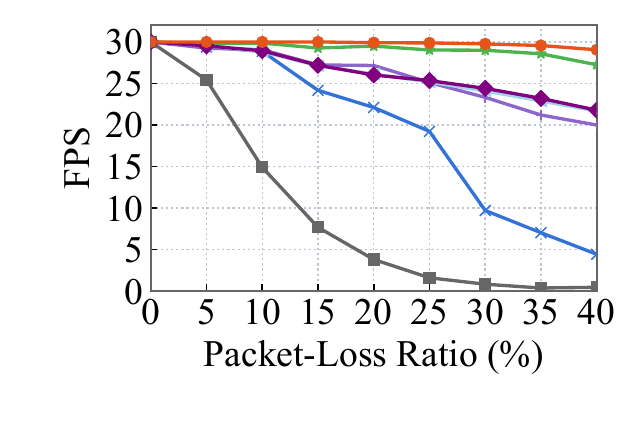} \\[-1.8mm]
        \includegraphics[width=\linewidth]{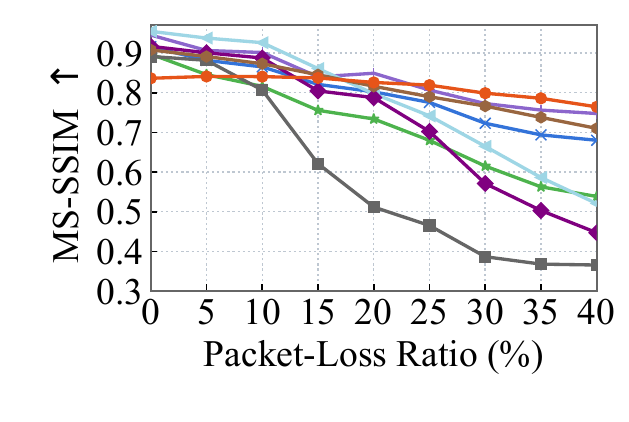} &
        \includegraphics[width=\linewidth]{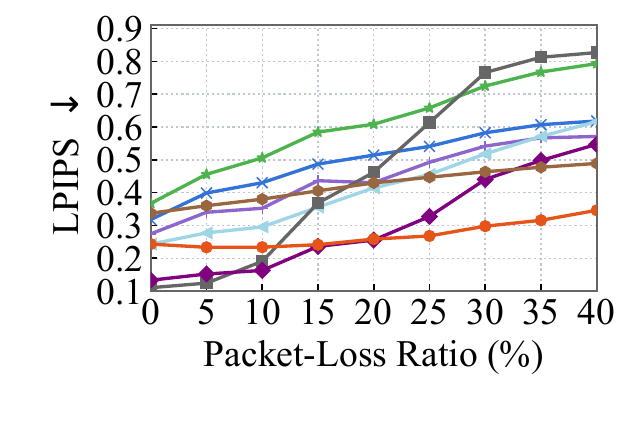} &
        \includegraphics[width=\linewidth]{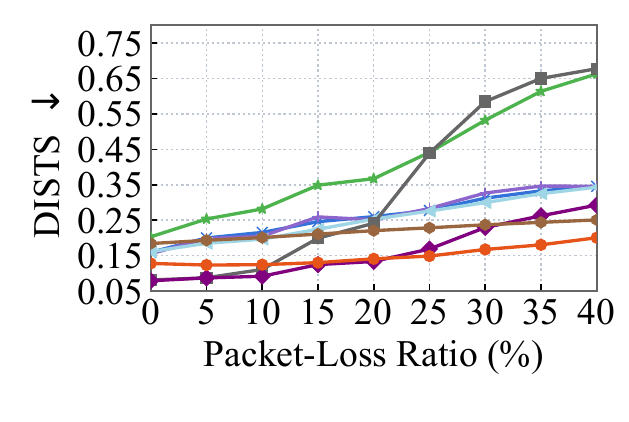} &
        \includegraphics[width=\linewidth]{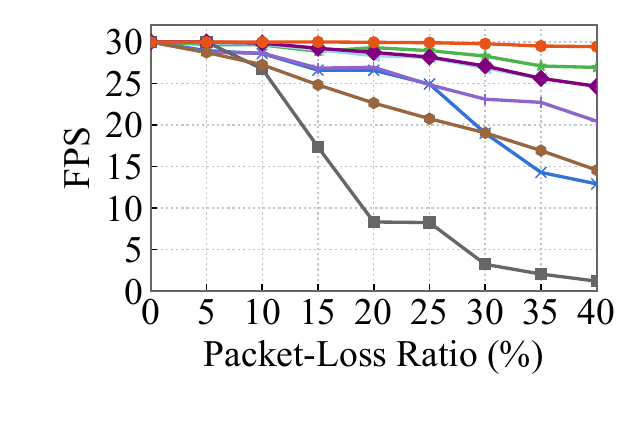}\\[-2.8mm]
    \end{tabular*}
    \endgroup
    \caption{Loss-resilience comparison on UVG at target bitrates of 500~kbps (top row) and 800~kbps (bottom row). The columns report MS-SSIM, LPIPS, DISTS, and effective decoder-output FPS. At their lowest usable bitrate points, DCVC-RT and GLC-Video exceed the 500-kbps target at 20\% loss, reaching 579.3 and 683.8~kbps, respectively. GRACE is shown as an off-tier reference using its lowest model, with measured bitrates of 1.582\(\sim\)2.752~Mbps.}
    \label{fig:loss_resilience_comparison}
\end{figure*}

\noindent\textbf{GVC-LR and GRACE Settings.}
GVC-LR and GRACE do not use transport-layer FEC, RTX, or PLI. The plotted GRACE reference uses the lowest public model, a 200-ms receiver lifetime, and protects the I-frame from packet loss; P-frames follow the lossy trace. It uses independent sender and receiver states, optimistic encoding, reliable 20-ms received-packet bitmap feedback, and decoder-only replay from the earliest newly reported incomplete frame. In contrast, GVC-LR does not protect its initial I-frame. It uses four independently decodable descriptions and the P-frame QP-offset pattern $[0,1,0,1]$. Receiver deadlines are 200~ms at both 500 and 800~kbps. GVC-LR decodes complete frames immediately upon arrival and triggers partial-description concealment for incomplete frames as soon as a 50-ms wait window expires, avoiding retransmission stalls.
At 500~kbps, the initial I-frame and first P-frame are packetized independently, after which adjacent P-frames are interleaved in description-major order to prevent multiple descriptions from being packaged together. At 800~kbps, each frame is packetized independently to avoid additional inter-frame delay. These receiver deadlines exclude codec execution time. A separate codec-inclusive steady-state replay on an RTX 4090 allocates 64~ms to encoding and transport and 36~ms to decoding within a 100-ms deadline.

\noindent\textbf{Metrics.}
For packet-loss experiments, we report transport bitrate, MS-SSIM, LPIPS, DISTS, effective decoder-output FPS, and frame-delivery delay. A frame counts as native output if the decoder produces a reconstruction from packets admitted by the receiver deadline. Otherwise, the receiver repeats the most recently displayed frame. Frozen frames are excluded from the effective decoder-output FPS but are included as repeated frames when computing quality over the complete 150-frame displayed timeline. Results are averaged over all sequences and seeds. Reliable-delivery experiments report codec bitrate, LPIPS, DISTS, FID, and KID~\cite{binkowski2018demystifying}.

Frame-delivery delay is measured from the source-frame timestamp to reconstruction readiness (excluding codec runtime in the main transport simulation). To capture delay and availability jointly, the delay CDF keeps all 4,200 source frames in the denominator and includes only frames reconstructed before the receiver deadline; undelivered frames are not clamped to the deadline, so each curve's plateau equals its on-time reconstruction rate. Median and tail delay denote the 50th and 90th percentiles, respectively, where defined.

\subsection{Results}

We first examine whether the multi-description design retains the perceptual coding efficiency of the generative backbone under reliable delivery. We then evaluate end-to-end robustness under packet loss, followed by frame-level quality, delivery delay, and runtime analyses.

\noindent\textbf{Perceptual Coding under Reliable Delivery.}
Fig.~\ref{fig:perceptual_compression} compares rate-perception performance on MCL-JCV without transport overhead. GRACE is omitted because its lowest operating bitrate exceeds 1,500~kbps and therefore falls outside the range shown in the figure. GVC-LR consistently improves LPIPS, DISTS, FID, and KID over the traditional codecs and distortion-oriented neural codecs in the evaluated ultra-low-bitrate range. GLC-Video attains lower LPIPS, DISTS, and FID at its four available operating points, whereas GVC-LR provides a broader rate range and lower KID. Compared with GVC-RT, GVC-LR trades some LPIPS- and DISTS-based coding efficiency for partial decodability and loss resilience.

\noindent\textbf{End-to-End Loss Resilience.}
Fig.~\ref{fig:loss_resilience_comparison} summarizes the aggregate UVG results at 500~kbps and 800~kbps. GVC-LR maintains high native-output availability as packet loss increases to 40\%, whereas GVC-RT+WebRTC degrades markedly under higher loss. DCVC-RT and GLC-Video cannot meet 500~kbps at their lowest usable settings under high loss. Their measured bitrates reach 579.3 and 683.8~kbps at 20\% loss, respectively, and their perceptual quality and decoder-output frame rates still degrade substantially. GVC-LR also reaches 508.7~kbps at 40\% loss in the 500-kbps tier, where its minimum-rate setting cannot meet the target.

At the 800-kbps target and 40\% loss, GVC-LR reconstructs 98.1\% of frames, with lower LPIPS and DISTS than the WebRTC-based baselines. GRACE is shown only as an off-tier reference because its lowest public model uses measured bitrates of 1.582--2.752~Mbps. Overall, GVC-LR preserves perceptual quality and a nearly complete decoder-output timeline without relying on FEC or retransmission.

\begin{figure*}[!t]
    \centering
    \includegraphics[width=\textwidth]{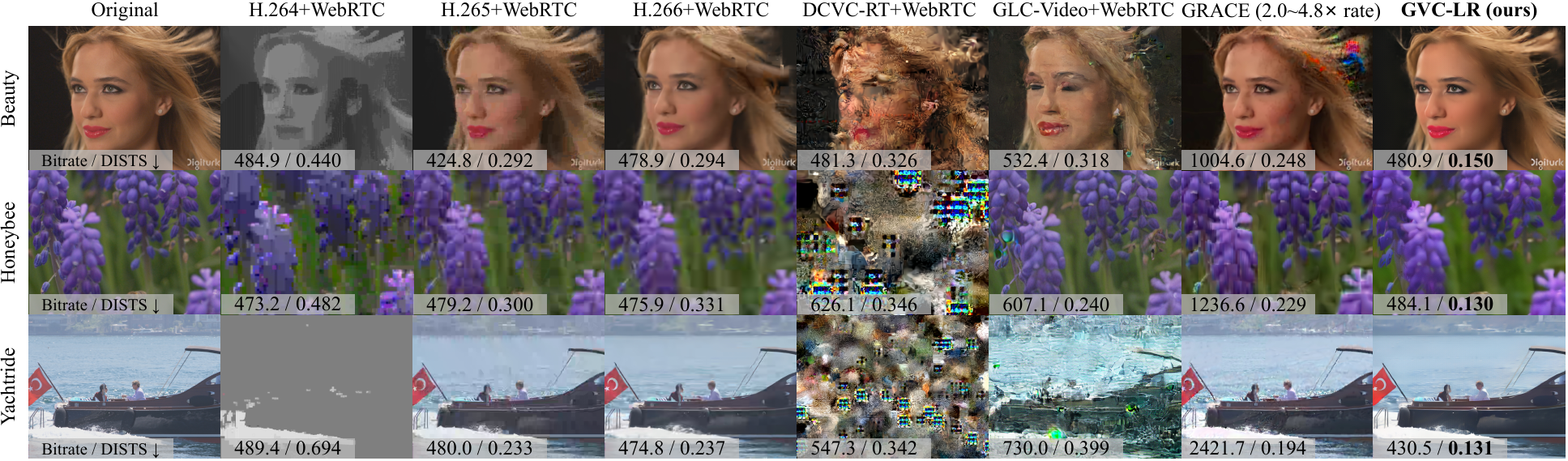}
    \caption{Visual comparison of the 100th frame from Beauty, HoneyBee, and YachtRide at 500~kbps and 20\% packet loss. The displayed regions are zoomed to make differences easier to discern.}
    \label{fig:visual_compression}
\end{figure*}

\begin{figure}[!t]
    \centering
    \includegraphics[width=\columnwidth]{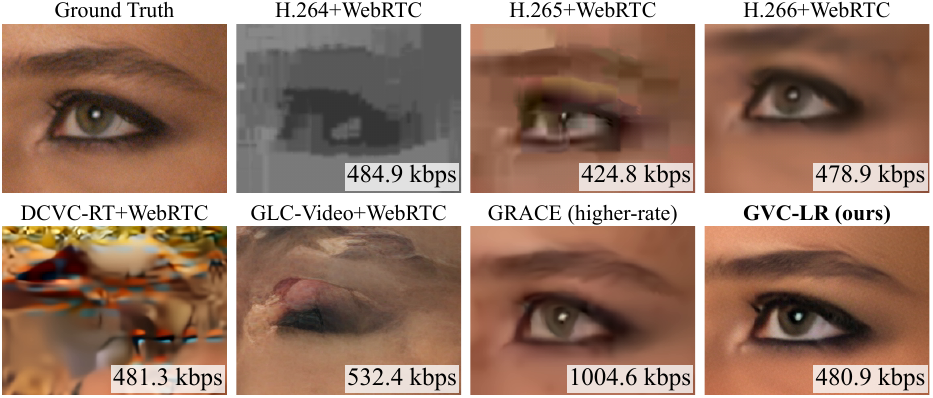}
    \caption{Right eye-region comparison on Beauty at a 500-kbps target bitrate and 20\% packet loss. All crops use the same region of source-frame index 100. Labels report actual transport bitrates. GRACE is shown as a higher-rate reference. The H.264, DCVC-RT, and GLC-Video crops are reconstructed from corrupted bitstreams under packet loss, whereas H.266 repeats the previous frame due to a stall.}
    \label{fig:eye_region_detail}
\end{figure}

\noindent\textbf{Visual Comparison.}
Fig.~\ref{fig:visual_compression} provides a frame-level comparison at the same temporal position across three representative sequences. H.264 exhibits severe blocking and structural corruption, while H.265 and H.266 retain the main scene content but lose fine textures. The stream-reliable learned codecs also exhibit error amplification, producing pronounced color and structural artifacts in several cases. In contrast, GVC-LR preserves facial structure, flower boundaries, and boat details at measured bitrates below 500~kbps. These examples support the aggregate results by showing that GVC-LR maintains perceptually coherent reconstruction across diverse content under severe packet loss.

The zoomed eye-region comparison in Fig.~\ref{fig:eye_region_detail} further shows that GVC-LR preserves sharper eyelashes, iris structure, and skin textures than H.265 and even the higher-rate GRACE reference, whereas other baselines suffer severe artifacts or frame freezes.

\begin{figure}[!t]
    \centering
    \begingroup
    \setlength{\tabcolsep}{0pt}
    \begin{tabular*}{\columnwidth}{@{\extracolsep{\fill}}*{2}{>{\centering\arraybackslash}p{0.49\columnwidth}}}
        \includegraphics[width=\linewidth]{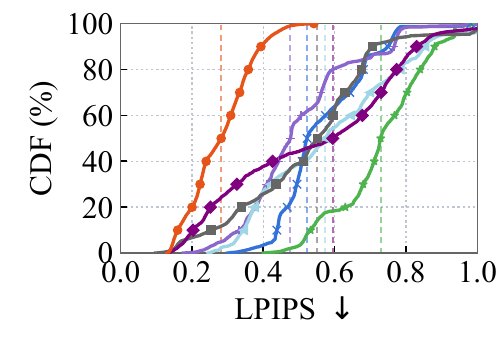} &
        \includegraphics[width=\linewidth]{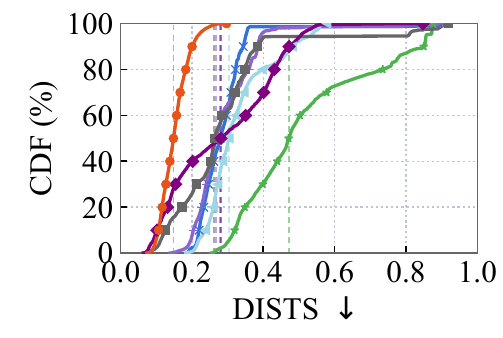} \\[-1.4mm]
        \includegraphics[width=\linewidth]{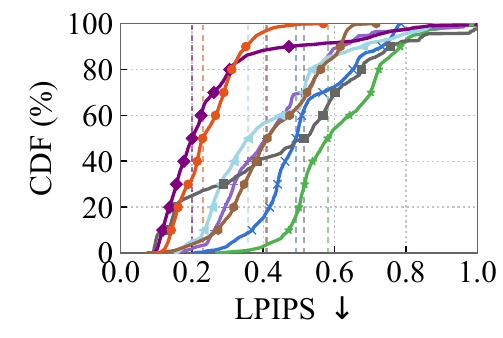} &
        \includegraphics[width=\linewidth]{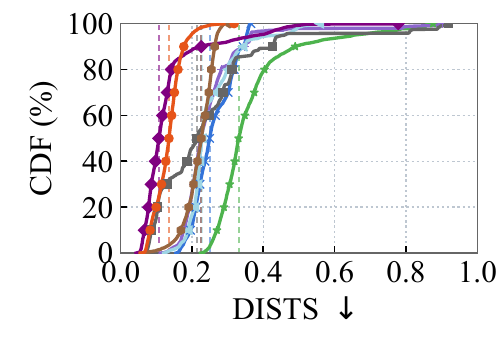} \\[-1.4mm]
    \end{tabular*}
    \endgroup
    \caption{Per-frame LPIPS and DISTS CDFs on UVG at a packet-loss rate of 20\% and target bitrates of 500~kbps (top row) and 800~kbps (bottom row), using the same legend as Fig.~\ref{fig:loss_resilience_comparison}. Dashed lines mark the medians; curves farther left indicate better quality.}
    \label{fig:per_frame_quality_cdf}
\end{figure}

\begin{figure}[!t]
    \centering
    \includegraphics[width=1.0\columnwidth]{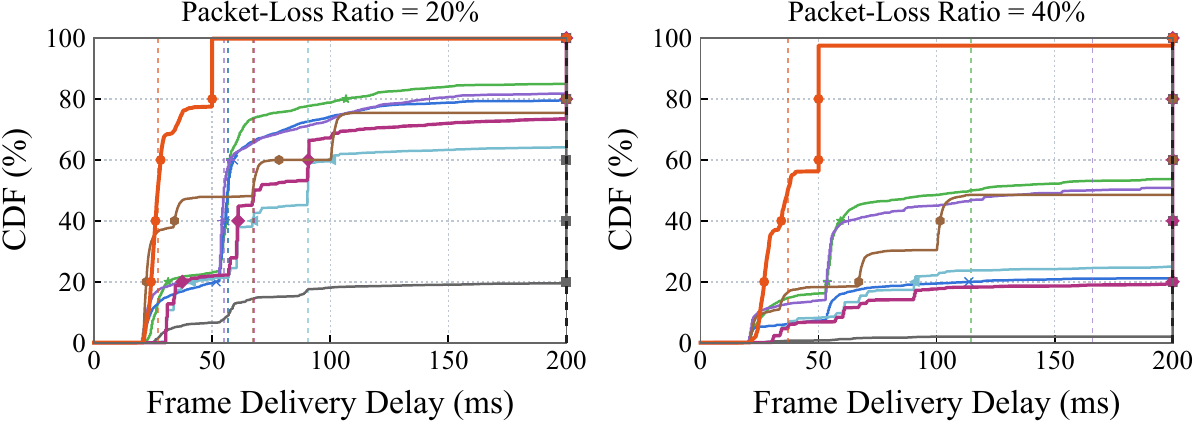}
    \caption{Frame-delivery-delay CDFs at different packet-loss rates, using the same legend as Fig.~\ref{fig:loss_resilience_comparison}. All methods except GRACE use the target bitrate of 800~kbps. Dashed lines mark median delays.}
    \label{fig:frame_delivery_delay_cdf}
\end{figure}

\noindent\textbf{Per-Frame Quality Stability.}
Fig.~\ref{fig:per_frame_quality_cdf} shows that the perceptual gains of GVC-LR extend across the displayed timeline rather than being driven by a small subset of frames. At 800~kbps, although GVC-RT+WebRTC achieves slightly lower median LPIPS and DISTS when WebRTC recovery succeeds, GVC-LR exhibits substantially shorter high-distortion tails and prevents severe quality collapses under loss.

\noindent\textbf{Frame-Delivery Delay.}
Fig.~\ref{fig:frame_delivery_delay_cdf} shows that GVC-LR keeps frame-delivery delay tightly concentrated as packet loss increases. In contrast, the WebRTC-based codecs develop increasingly long tails toward their playback deadline under higher loss. These results show that description-level recovery avoids retransmission waiting and preserves low-delay playback under unreliable delivery.

\begin{table}[!t]
    \caption{BD-rate performance on UVG and codec inference throughput measured on an NVIDIA RTX 4090 GPU.}
    \label{tab:gpu_inference_throughput}
    \centering
    \footnotesize
    \setlength{\tabcolsep}{2.5pt}
    \renewcommand{\arraystretch}{1.0}
    \newcommand{\tablegraycell}[2][c]{\begingroup
        \setlength{\fboxsep}{0pt}\leavevmode\hspace*{-\tabcolsep}\colorbox[gray]{0.88}{\kern\tabcolsep\makebox[\linewidth][#1]{\strut #2}\kern\tabcolsep}\hspace*{-\tabcolsep}\endgroup}
    \begin{tabular}{>{\raggedright\arraybackslash}m{0.20\columnwidth}*{6}{>{\centering\arraybackslash}m{0.11\columnwidth}}}
        \toprule
        \multirow[c]{2}{*}{Method}
        & \multicolumn{2}{c}{BD-Rate (\%)$\downarrow$}
        & {Enc.}
        & {Dec.}
        & {Param.}
        & {MACs} \\
        \cmidrule(lr){2-3}
        & LPIPS & DISTS & FPS & FPS & (M) & (G) \\
        \midrule
        DCVC-RT & {--21.1} & {+0.6} & \textbf{123.1} & \textbf{113.0} & {20.7} & {385} \\
        GLC-Video & \textbf{--95.4} & \textbf{--90.7} & 6.6 & 3.9 & 125.3 & 6322 \\
        GRACE & {+1595.6} & {+714.5} & {8.4} & {31.4} & {4.75} & {1601} \\
        \tablegraycell[l]{GVC-LR (ours)}
        & \tablegraycell{\underline{--68.5}}
        & \tablegraycell{\underline{--70.2}}
        & \tablegraycell{\underline{111.5}}
        & \tablegraycell{\underline{43.3}}
        & \tablegraycell{{58.4}}
        & \tablegraycell{{704}} \\
        \bottomrule
    \end{tabular}
    \parbox{0.96\columnwidth}{\scriptsize\textit{Note:} BD-Rate is evaluated on the UVG dataset using VTM-17.0 as the anchor. \textbf{Bold} and \underline{underlined} values indicate the best and second-best performance, respectively.}
\end{table}

\noindent\textbf{Rate-Perception and Runtime Efficiency.}
Beyond transport robustness, practical deployment requires both perceptual coding efficiency and real-time codec throughput. Table~\ref{tab:gpu_inference_throughput} compares stream-reliable compression codecs with loss-resilient codecs on UVG, with runtime measured on an NVIDIA RTX 4090 GPU. The reported GVC-LR throughput is averaged over three runs and includes actual entropy processing. Among the stream-reliable codecs, DCVC-RT prioritizes computational efficiency, whereas GLC-Video provides generative reconstruction at substantially higher complexity. GRACE introduces native packet-loss resilience but remains distortion-oriented and does not support real-time encoding in our evaluation. GVC-LR is the only evaluated method that combines generative reconstruction, native packet-loss resilience, and real-time operation. To the best of our knowledge, GVC-LR is the first source-resolution, real-time generative video codec with native packet-loss resilience.

\begin{figure}[!t]
    \centering
    \includegraphics[width=\columnwidth]{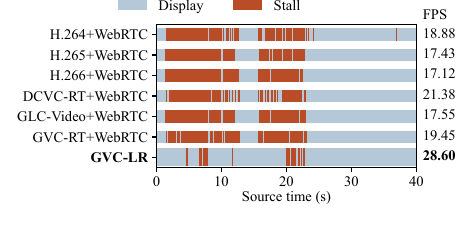}
    \includegraphics[width=\columnwidth]{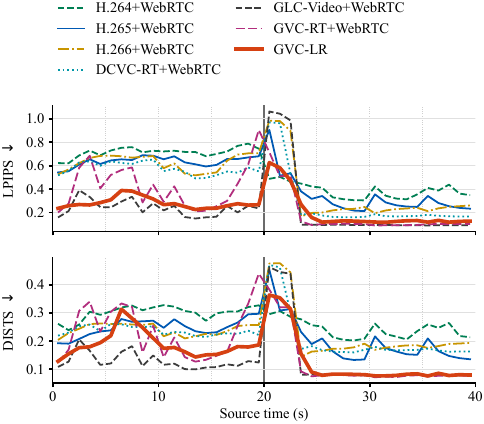}
    \caption{Frame-output timelines and per-second perceptual quality under a measured network trace over a continuous 40~s window. The receiver deadline is 900 ms for both GVC-LR and the WebRTC baselines. The top panel shows reconstructed-frame availability, while the bottom panels report LPIPS and DISTS over the displayed timeline.}
    \label{fig:measured_trace_continuity}
\end{figure}

\noindent\textbf{Codec-Inclusive Timing.}
In the separate codec-inclusive RTX 4090 replay in Table~\ref{tab:codec_inclusive_runtime}, all 894 tested P-frames complete within 100~ms with queueing retained. The deadline allocates 64~ms to encoding and transport and 36~ms to decoding. Compared with the standalone codec benchmark in Table~\ref{tab:gpu_inference_throughput}, the slightly lower encoding throughput reflects end-to-end transport and queueing overhead in steady-state replay.

\begin{table}[!t]
    \caption{Codec-inclusive steady-state replay on an RTX 4090, averaged over three sequences.}
    \label{tab:codec_inclusive_runtime}
    \centering
    \footnotesize
    \setlength{\tabcolsep}{2.2pt}
    \renewcommand{\arraystretch}{1.05}
    \begin{tabular*}{\columnwidth}{@{\extracolsep{\fill}}lrrrr@{}}
        \toprule
        Loss & \shortstack{Enc.\\FPS} & \shortstack{Dec.\\FPS}
        & \shortstack{Transport\\(kbps)} & \shortstack{Within\\100~ms} \\
        \midrule
        0\%  & 87.50 & 41.04 & 562.30 & 100\% \\
        20\% & 93.78 & 40.61 & 661.07 & 100\% \\
        \bottomrule
    \end{tabular*}
    \par\vspace{1mm}
    \parbox{\columnwidth}{\scriptsize\textit{Note:}
    FPS and transport bitrate are arithmetic means over Beauty, Jockey,
    and YachtRide. The completion rate is 447/447 at each loss rate.
    Platform: Intel Xeon Gold 6226R (2.90~GHz) and RTX 4090, with FP16,
    custom CUDA kernels, and native rANS.
    Codec FPS includes actual entropy processing.
    Completion statistics retain queueing and exclude startup and input
    preparation. Transport bitrate covers each complete 150-frame session.}
\end{table}

\noindent\textbf{Measured Trace.}
The measured-trace replay in Fig.~\ref{fig:measured_trace_continuity} evaluates GVC-LR under bursty packet loss and variable network delays. Over a continuous 40-s window, the packet-loss rate reaches 31.61\% in the first 25~s and drops to 0.62\% in the remaining 15~s, with an overall loss rate of 19.99\%. The replayed one-way packet delays exhibit a P90 of 564.22~ms, indicating substantial delay variation. While the receiver deadline is 900 ms under this high-jitter trace, incomplete frames in GVC-LR trigger partial-description concealment once a 700-ms wait window expires rather than stalling for retransmissions. Its longest playback stall is only 0.57~s, versus at least 1.57~s for the WebRTC baselines. GVC-LR also achieves better perceptual quality, demonstrating robust frame reconstruction under burst losses and time-varying delays.

\begin{figure}[!t]
    \centering
    \includegraphics[width=\columnwidth]{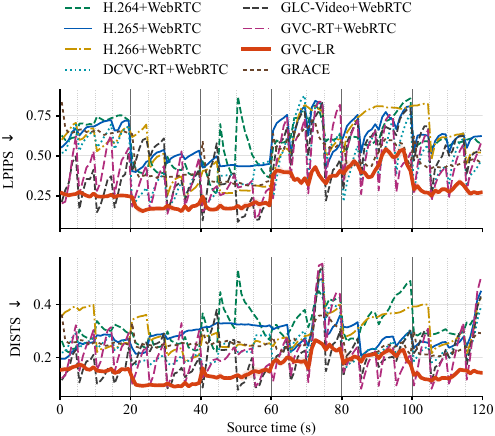}
    \caption{Quality trajectories over 120-s sessions at 20\% IID loss. Receiver deadlines are 200~ms for WebRTC, GRACE, and GVC-LR. Curves show four-seed means of 1-s windows; shading denotes one sample standard deviation for GVC-LR. Solid and dotted vertical lines mark content transitions and periodic I-frame refreshes, respectively.}
    \label{fig:long_session_quality}
\end{figure}

\noindent\textbf{Sustained Streaming.}
The 120-s quality trajectories in Fig.~\ref{fig:long_session_quality} further examine sustained operation under 20\% IID loss. Across four seeds, GVC-LR maintains near-full native output with a maximum consecutive output gap of one frame. GVC-LR shows smaller within-content quality fluctuations than GVC-RT+WebRTC.

\subsection{Ablation Study}

The ablations use HEVC Class~B with four descriptions and a 5\% P-frame description-loss rate, while I-frame descriptions remain intact. All PLC variants share identical bitstreams, loss positions, and reference states. Table~\ref{tab:plc_ablation} compares spatial PLC against previous filling and temporal PLC variants with spatial PLC fixed. Quality and BD-rate are evaluated on loss-affected frames.

Spatial PLC improves perceptual recovery beyond previous filling, showing that history initialization alone does not replace learned recovery.

For temporal PLC, an independent feature extractor provides the strongest recovery. Direct sharing avoids a separate extractor but weakens the LPIPS result. Fine-tuning the temporal PLC recovers nearly all of the independent-extractor benefit while keeping the shared feature extractor frozen.

\begin{figure}[!t]
    \centering
    \includegraphics[width=\columnwidth]{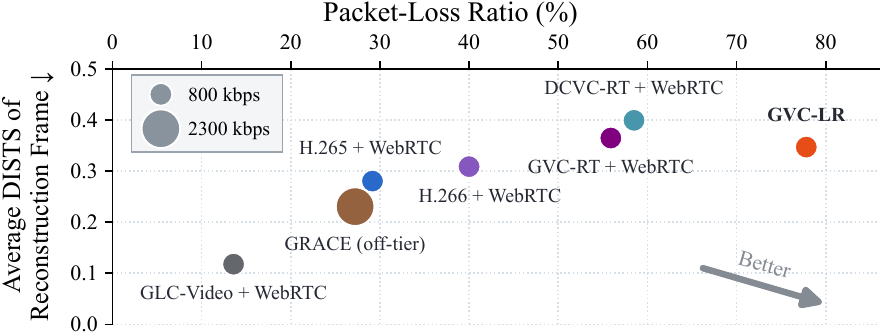}
    \caption{Perceptual quality versus packet-loss tolerance at 20 native decoder-output FPS. Each point shows the configured packet-loss ratio (horizontal axis) and average DISTS of reconstructed frames (vertical axis) at the 20-FPS operating threshold. Marker size indicates transmission bitrate, with larger markers representing higher bitrates. Points toward the lower right indicate better overall performance.}
    \label{fig:native_dists_at_20fps}
\end{figure}

\begin{table}[!t]
    \caption{Incremental PLC recovery with identical bitstreams and loss positions.}
    \label{tab:plc_ablation}
    \centering
    \footnotesize
    \setlength{\tabcolsep}{2.6pt}
    \renewcommand{\arraystretch}{1.08}
    \begin{tabular*}{\columnwidth}{@{\extracolsep{\fill}}lrrrr@{}}
        \toprule
        & \multicolumn{2}{c}{Mean quality$\downarrow$} & \multicolumn{2}{c}{BD-rate (\%)$\downarrow$} \\
        \cmidrule(lr){2-3}\cmidrule(lr){4-5}
        Variant & LPIPS & DISTS & LPIPS & DISTS \\
        \midrule
        \multicolumn{5}{l}{\textit{Spatial recovery; temporal PLC off}} \\
        Previous fill; both PLCs off & 0.233 & 0.121 & 0.00 & 0.00 \\
        Spatial PLC & 0.226 & 0.117 & $-7.52$ & $-8.63$ \\
        \midrule
        \multicolumn{5}{l}{\textit{Temporal correction; spatial PLC fixed}} \\
        Off & 0.226 & 0.117 & 0.00 & 0.00 \\
        Independent extractor & \textbf{0.222} & \textbf{0.107} & \textbf{$-5.63$} & \textbf{$-28.33$} \\
        Shared extractor & 0.227 & 0.115 & $+1.50$ & $-6.49$ \\
        Shared feature extractor, fine-tuned & 0.222 & 0.107 & $-5.50$ & $-27.60$ \\
        \bottomrule
    \end{tabular*}
    \par\vspace{1mm}
    \parbox{\columnwidth}{\scriptsize\textit{Note:} The two panels use different anchors; their BD-rates must not be added. In the final row, the shared feature extractor is frozen and only the temporal PLC residual and gating heads are fine-tuned.}
\end{table}

\subsection{Summary}

Overall, the experimental results demonstrate that GVC-LR achieves a favorable balance among perceptual coding efficiency, loss resilience, computational complexity, and real-time delivery. Under reliable delivery, GVC-LR retains the perceptual advantages of generative coding at ultra-low bitrates, while introducing independent description decoding for loss resilience. Under packet loss, lightweight spatiotemporal PLC and feedback-controlled reference synchronization maintain perceptual quality and playback continuity without packet retransmission. At an 800-kbps target and 40\% packet loss, GVC-LR successfully reconstructs 98.1\% of frames. Codec-inclusive evaluations further confirm real-time operation, while measured-trace replay and 120-s streaming sessions demonstrate robustness against burst losses, delay variations, and temporal error propagation.

To compare packet-loss tolerance under a common frame-availability requirement, we progressively increase the packet-loss ratio for each codec to identify the maximum loss rate at which it maintains at least 20 native decoder-output FPS. Fig.~\ref{fig:native_dists_at_20fps} reports the corresponding packet-loss tolerance and perceptual quality of reconstructed frames, with marker size indicating the transmission bitrate. Notably, GVC-LR sustains 20 FPS even under 78\% link-level packet loss, highlighting its ability to maintain video delivery under extreme network impairments.

\section{Conclusion}
We have presented GVC-LR, a low-delay generative video codec designed for real-time transmission under ultra-low bandwidth and packet loss. GVC-LR partitions the coding latent into balanced, independently entropy-decodable descriptions, recovers unavailable positions via generative-space-aligned spatial and temporal PLC, and employs frame-level feedback to synchronize the predictive state while excluding concealed P-frame features from reference updates. Extensive offline, WebRTC, and measured-trace evaluations confirm that GVC-LR maintains stable perceptual quality and low-delay playback on unreliable low-bandwidth links, sustaining 20 FPS even under 78\% packet loss without retransmission.

Two challenges remain for future investigation. First, generative reconstruction at ultra-low bitrates may still synthesize local textures that deviate from the source, motivating more controllable perception-fidelity trade-offs. Second, GVC-LR relies on frame-level feedback and completely received P-frames to advance its confirmed reference; under sustained extreme packet loss or impaired reverse channels, infrequent updates can induce temporal reference staleness, making feedback-free or partially synchronized state evolution a promising direction for future work.

\end{document}